\documentclass[intlimits,twoside,a4paper]{article}
\usepackage[cp1251]{inputenc}
\usepackage[cp1251]{inputenc}
\usepackage[eqsecnum]{cmpj3}
\usepackage{graphicx}
\usepackage{enumitem}

\issue{2026}{29}{4}{43602}
\doinumber{10.5488/CMP.29.43602}

\title[Collective dynamics in molten CuCl]%
{\textit{Ab initio} study of collective dynamics in molten CuCl}
\author[T. Bryk, A. P. Seitsonen]{T. Bryk\orcid{0000-0002-4360-0634}\refaddr{label1,label2}\thanks{Corresponding author: \email{bryk@icmp.lviv.ua}.},
        A. P. Seitsonen\orcid{0000-0003-4331-0650}\refaddr{label3}}
\addresses{
\addr{label1} Yukhnovskii Institute for Condensed Matter Physics of the National Academy of Sciences of Ukraine,  79011 Lviv, Ukraine
\addr{label2} Institute of Applied Mathematics and Fundamental Sciences, Lviv National Polytechnic University,  79013 Lviv, Ukraine
\addr{label3} D\'{e}partement de Chimie, \'{E}cole Normale Sup\'{e}rieure, 24 rue Lhomond,  75005 Paris, France
}

\Keywords{molten salts, dispersion law, sound propagation, optic-like excitations, ab initio molecular dynamics}

\date{Received 16 September 2026; revised 19 October 2026; accepted 21 October 2026; published 30 December 2026}
\begin{document}

\maketitle

\begin{abstract}
We report \textit{ab initio} simulations and analysis of collective dynamics in molten CuCl at 773~K. Static and dynamic properties 
are compared from simulations with two different treatments of the exchange-correlation effects in the density functional theory-Kohn--Sham equations: by the generalized gradient approximation PBE and by a hybrid functional with screened exact exchange HSE06. Electron density of states shows practically a vanishing electronic gap with the PBE, while application of the
hybrid exchange-correlation functional results in a small gap of $\sim 0.2$~eV. Dispersion of acoustic and optic branches of collective excitations 
were obtained and compared for both approximations for exchange-correlation effects from analysis of time correlation functions using 
the approach of generalized collective modes.     
\printkeywords
\end{abstract}

\section{Introduction}

Molten salts, being multi-component liquids with long-range Coulomb interactions, attract 
considerable attention in theoretical \cite{Mar,Han,Gia76,Par79,Rov86,Bry04}, 
experimental \cite{Edw75,Dem04,Dem05,Hos19,Dem21} 
and simulation \cite{Dix75,Cic76,San76,Dix76,Dix77,Ada77,Anw03,Bry05,Coc25} studies of their 
structural, thermodynamic and transport properties. The existence of the long-range interaction 
leads to screening effects in their microscopic structure, when the particles 
of the opposite electric charge preferentially form the first coordination shell \cite{Mar}. Furthermore, 
this screening effect and the general condition of electroneutrality of the system lead
to the exact long-wavelength asymptote $\sim k^2$ of the charge-charge $S_{QQ}(k\to 0)$ and 
concentration-concentration $S_{cc}(k\to 0)$ static structure factors \cite{Sti68,Han,Bry08},
while the partial static structure factors of the positively ($+$) and negatively ($-$) charged ions
tend exactly to the same values in the long-wavelength limit $k\to 0$. Here, $k$ denotes
the wave number.

Very specific effects due to the long-range interactions exist in collective dynamics of molten
salts. One feature is the well-defined high-frequency long-wavelength excitations called optic-like 
modes, in which the nearest neighbours of different charge move with opposite 
phases in contrast to the
long-wavelength acoustic modes. Moreover, in comparison with regular liquid mixtures 
(where overdamped optic-like modes exist too \cite{Bry00,Bry02}) in molten salts there
exists a long-wavelength frequency gap between the longitudinal (LO) and transverse optic
(TO) modes in analogy with the ionic crystals and Lyddane--Sachs--Teller relation 
\cite{Lyd41,Mar82}. Another specific feature of molten salts (which is defined 
by local electroneutrality) is a quick $k$-independent concentration (charge) 
relaxation, which differs completely from the $\sim k^{-2}$ concentration relaxation in liquid 
non-Coulombic mixtures, i.e., in molten salts even on macroscopic distances one will not 
observe signals from the concentration relaxation which are well observed in simple liquid
mixtures and result in a large Landau--Placzek ratio of binary liquids~\cite{Bry11b}.
A generalized hydrodynamic theory of collective dynamics in binary liquids and 
molten salts in particular is much more sophisticated than it is for 
one-component liquids. A simplified matrix version of solving the generalized 
Langevin equation without an account for energy fluctuations (i.e., in viscoelastic 
approximation for binary liquids) was suggested in 
reference~\cite{Chu96}, while the most consistent generalized hydrodynamic approach 
for binary liquids was suggested in the 1990s in \cite{Wes92,Bry97}.

\textit{Ab initio} simulations allow one to explicitly treat  the polarization effects in the 
electronic subsystem. One may even define the total charge density composed of point positive 
charged ions and negatively charged electron density and study the electron-ion \cite{Kle14} 
and total charge-charge structure
factors $S_{QQ}(k)$~\cite{Bry20} and their features. Collective dynamics and specific 
screening effects due to electron density fluctuations have been studied in several simple 
molten salts with \textit{ab initio} molecular dynamics (AIMD): NaCl \cite{Bry08}, NaI \cite{Bry09}, 
RbF \cite{Bry10b}. Very recently a theoretical scheme based on an approach of generalized 
collective modes (GCM) in combination with the AIMD was suggested \cite{Bry23} and applied to 
collective dynamics of NaCl. More recently it was shown in \cite{Bry24} that in binary 
liquids with a long-range Coulomb interaction one observes anomalously large viscoelastic 
increase from adiabatic $c_s$ to high-frequency $c_{\infty}$ speed of sound, and that increase can be 
comparable to the increase from regular to ``fast'' sound in liquid binary alloys with 
disparate mass.

Another interesting issue is the atomic structure and collective dynamics in non-simple
molten salts with partial covalent bonding, in which the cations are not simple alkali 
or alkaline earth elements like
Na, K, or Ca and Mg. Here, we will study the case of molten CuCl by AIMD simulations. 
The crystalline CuCl is a semiconductor with a direct electronic gap of 3.09~eV at the centre of
the first Brillouin zone as estimated from \textit{ab initio} calculations \cite{Kle79}, in fair agreement
with the experimental value of 3.4~eV~\cite{Car63}. Liquid CuCl was studied by neutron 
diffraction experiments with isotopic substitution~\cite{Pag71,Eis82}. 
From these experimental studies, the partial pair distribution functions $g_{ij}(r)$ were 
obtained, which
suggested short-range localized bonding between Cu and Cl, while well-defined 
oscillations of $g_\text{ClCl}(r)$ could correspond to well-defined pseudo-ordered matrix
in the melt. It was suggested from the featureless broad partial Cu-Cu pair distribution 
that mobile Cu ions could behave in some analogy with the behavior of ions in 
superionic conductors. Among simulation studies we would like to mention
reverse Monte Carlo modeling and molecular dynamics of a polarizable ion model 
of CuCl~\cite{Alc16}. It was shown that the account of polarization in comparison 
with the rigid-ion model allows one to obtain more featureless Cu-Cu pair 
distribution in agreement with the neutron diffraction experiments.
In liquid CuCl, the width of the gap is unknown. Here, we  apply two different 
exchange-correlation functionals within the density functional 
theory~\cite{Hoh64} to find out the value of the electronic gap in liquid CuCl. 
All the important structural and dynamic properties of molten CuCl are  
reported hereafter.

The remaining part of the paper is organized as follows: In the next section we 
provide details of the AIMD simulations, section III contains the results and 
discussion on partial pair distribution functions, single-particle dynamics and 
collective excitations in molten CuCl.
The last section summarises the findings of the present study.

\section{Methodology}

\textit{Ab initio} molecular dynamics simulations of molten CuCl were performed 
by CP2K package~\cite{CP2K} using 
a system of 512 particles at density 3.67~g/cm$^3$ and temperature 773~K in a cubic box with periodic boundary 
conditions. The initial configuration was constructed from a cube of crystal lattice, and we made sure
to drop the initial part of the simulation as equilibration from the trajectories. Temperature control in the NVT (constant particle number, volume and temperature) 
ensemble was provided by Nos\'{e}-Hoover thermostat. Time step in AIMD simulations was 2~fs.

The electron-ion interactions were represented by Goedecker--Teter--Hutter
dual-space Gaussian pseudopotentials \cite{Goe96} with 11 and 7 electrons for Cu and
Cl, respectively. The orbitals and the density were expanded in basis sets DZVP-MOLOPT-SR and in a plane wave basis set up to $E_\text{cut} = 400$~Ry; the method Gaussian and augmented-plane-wave (GAPW) \cite{Lip99} was used, enabling such a low 
cut-off energy $E_\text{cut}$.

\begin{figure}
  \centerline{\includegraphics[scale=0.45]{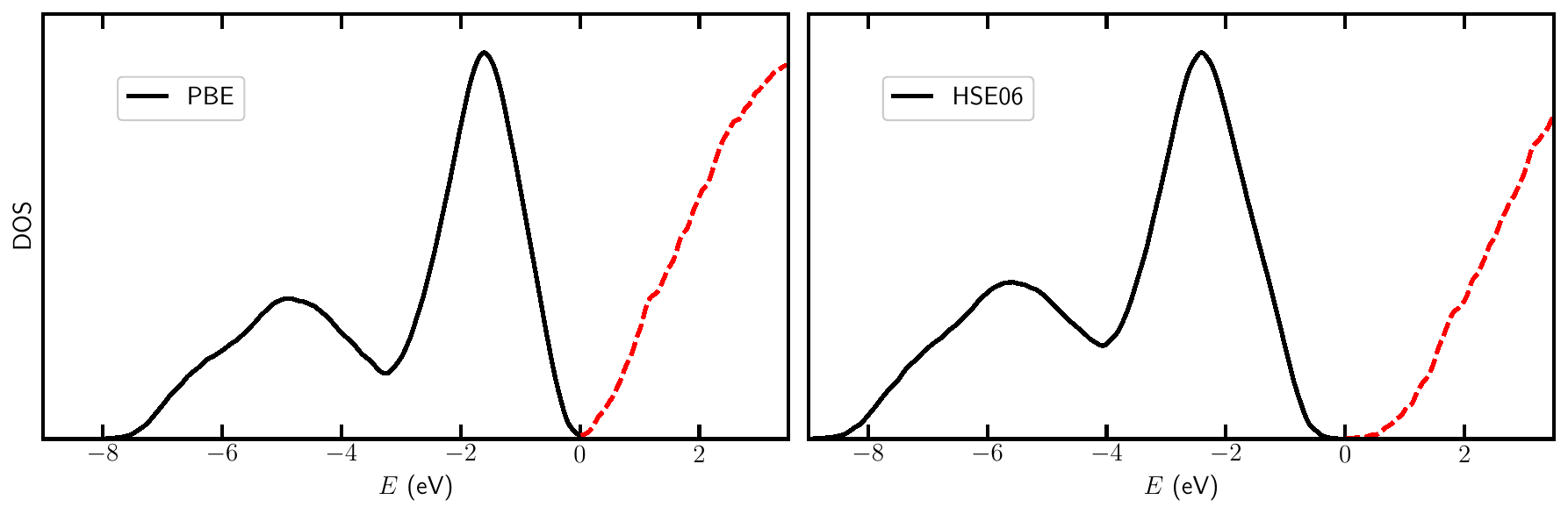}}
    \caption{(Colour online) Electron density of states in molten CuCl from \textit{ab initio} simulations
      with PBE (left-hand panel) and HSE06 (right-hand panel). The dashed lines correspond
      to unoccupied electronic states.} \label{EDOS}
\end{figure}

First we performed AIMD with the exchange-correlation effects approximated within the Perdew--Burke--Ernzerhof
formulation~\cite{Per96} of the generalized gradient approximation (PBE). The density of 
the electronic states in molten CuCl, estimated with the PBE, is shown in figure~\ref{EDOS}a. This approach yields
a practically absent electronic gap between the localized and delocalized electronic states, as is 
usually observed in molten salts. Hence, the molten CuCl in PBE simulations is rather a semimetal
than a standard ionic binary liquid. Therefore we also applied  another exchange-correlation approximation,
a hybrid one with a screened exact exchange HSE06 \cite{Kru06} (which is essentially the 
Heyd--Scuseria--Ernzerhof exchange-correlation functional \cite{Hey03} with parameters 
$\alpha=1/4$ and $w=0.2$, corresponding to a share of exact short-range Hartree-Fock 
exchange and a parameter controlling the short-rangeness of the interaction, respectively), which however requires much more computational efforts.
In figure~\ref{EDOS}b we show the electronic DOS for molten CuCl from simulations with HSE06, and 
one can see that in HSE06, the valence and conduction bands are shifted in opposite 
directions with respect to the PBE simulations. We can estimate 
a small gap between the occupied and unoccupied states $\sim 0.2$~eV.

In this study we compare structural and dynamic properties of CuCl 
from AIMD simulations with PBE and HSE06 exchange-correlation functionals. Collective dynamics is represented by both PBE and HSE06 simulations. However, the collective time 
correlation functions 
are extremely sensitive to the available number of configurations obtained in AIMD, 
and since the simulations with HSE06 are extremely time consuming we 
had less configurations of production run in AIMD with HSE06 that resulted in 
less-converged tails of partial density-density time correlation functions for
HSE06.

The collective dynamics of molten salts can be studied via an eigenmode analysis of 
partial density-density and current-current time correlation functions as it was suggested in 
\cite{Bry23}. The partial density-density time correlation functions 
$F_{AB}(k,t)=\langle n(-k,0) n(k,t)\rangle$ were directly estimated from the AIMD-derived particle 
trajectories ${\bf r}_{l,j}(t)$ via Fourier components of partial densities
\begin{equation}\label{nA}
n_{l}({\bf k},t)=\frac{1}{\sqrt{N_l}}\sum_{j=1}^{N_l}\re^{-\ri{\bf kr}_{l,j}(t)}, \quad l=A,B.
\end{equation}
Similarly, the Fourier components of partial longitudinal mass-currents were sampled from the 
trajectories and velocities of particles along the trajectories, ${\bf v}_j(t)$,
\begin{equation}\label{JA}
J^L_{l}({\bf k},t)=\frac{m_l}{|{\bf k}|\sqrt{N_l}}\sum_{j=1}^{N_l}{\bf kv}_{l,j}(t)
\re^{-\ri{\bf kr}_{l,j}(t)},
 \quad l=A,B,
\end{equation}
and partial longitudinal current-current time correlation functions 
$F^L_{J_AJ_B}(k,t)=\langle J^L_A(-k,0) J^L_B(k,t)\rangle$ were calculated. 
In (\ref{JA}), $m_l$ corresponds to the mass of ions of kind $l$.
Furthermore, the analysis within the approach GCM
\cite{Mry95,Bry05,Bry23} required the knowledge of the microscopic forces ${\bf F}_{l,j}(t)$ acting on 
the ions of the kind $l$ in the 
calculation of the static correlators $\langle {\dot J}^L_A(-k,0) {\dot J}^L_B(k,t)\rangle$
with the extended partial dynamic variables
\begin{equation}\label{dJA}
{\dot J}^L_l(k,t)=\frac{1}{|{\bf k}|\sqrt{N_l}}\sum_{j=1}^{N_l}
\big[{\bf kF}_{l,j}(t)-\ri m_l({\bf kv}_{l,j}(t))^2\big]\re^{-\ri{\bf kr}_{l,j}(t)}, \quad l=A,B.
\end{equation}
All the static correlators among the dynamic variables from the following set
$$\{n_A(k,t),n_B(k,t),J^L_A(k,t),J^L_B(k,t),{\dot J}^L_A(k,t),{\dot J}^L_B(k,t)\}$$
were evaluated directly from the AIMD data.  The cross-correlators between them 
and Fourier-components of the energy density $e(k,t)$ were treated as fitting parameters 
in the $8\times 8$ generalized hydrodynamic matrix, constructed on the 
most general extended hydrodynamic set of eight dynamic variables
$$\{n_A(k,t),n_B(k,t),J^L_A(k,t),J^L_B(k,t),e(k,t),{\dot J}^L_A(k,t),
{\dot J}^L_B(k,t),{\dot e}(k,t)\}, \quad A={\rm Cu}, \quad B={\rm Cl},$$
 in order to recover the six AIMD-derived 
time correlation functions $F_{AB}(k,t)$ and $F^L_{J_AJ_B}(k,t)$ from their GCM replicas 
as suggested in \cite{Bry23}. All the $k$-dependent static correlators and time correlation
functions were averaged over the different directions of wave vectors with the same length.

\begin{figure}[b!]
	\centerline{\includegraphics[scale=0.5]{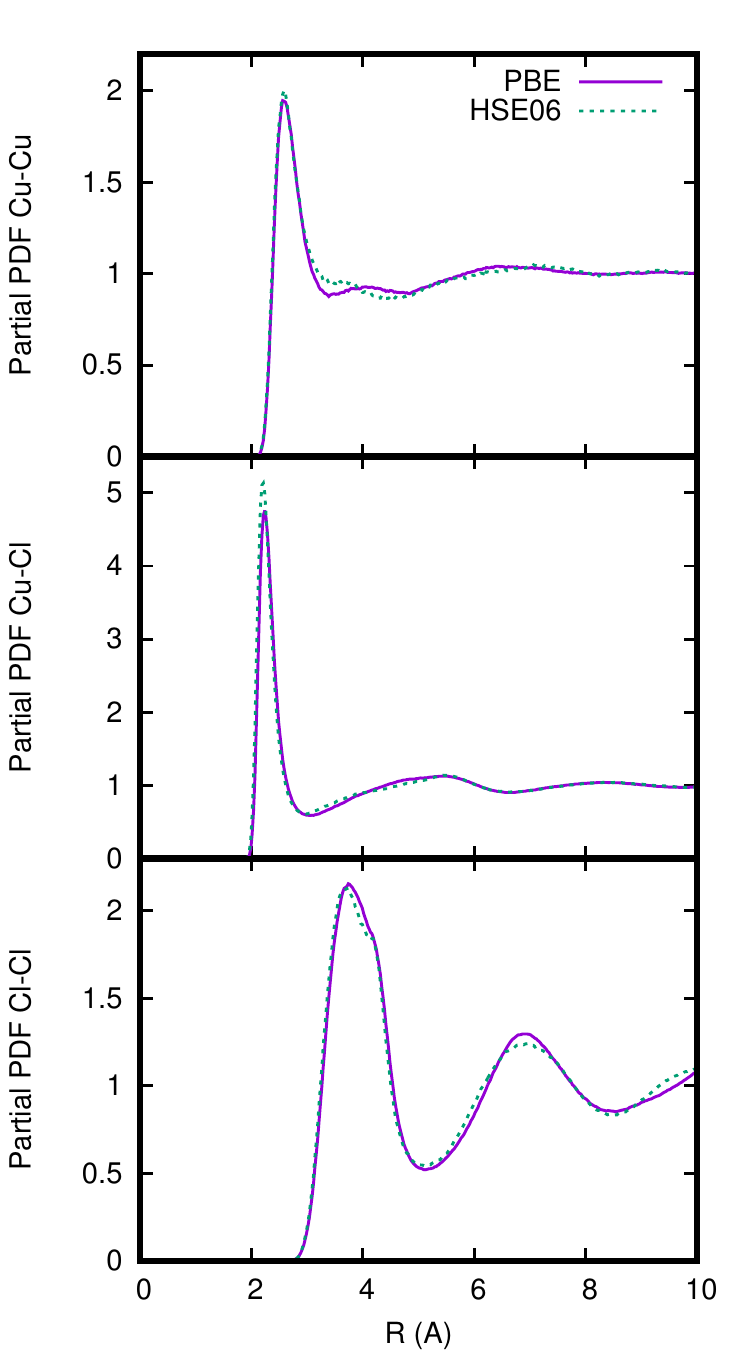}}
	\caption{(Colour online) Partial pair distribution functions of molten CuCl at
		$T=773$~K from \textit{ab initio} simulations obtained with the PBE 
		(solid lines) and the screened hybrid functional HSE06 (dashed lines).} \label{pdf} 
\end{figure}

\section{Results and discussion}

The partial pair correlation functions of molten CuCl from AIMD with PBE and HSE06
exchange-correlation functionals are shown in figure~\ref{pdf}. As is typical in molten salts, 
the Cu-Cl cross-correlation distribution is located at smaller distances than the first
peaks of the Cu-Cu and Cl-Cl distributions. This corresponds to screening of the ions by 
the oppositely charged particles in the first coordination shell. The difference in the partial 
pair distribution functions due to the different approximation of the
exchange-correlation functional is quite small: The location of the first maxima of Cu-Cu and 
Cu-Cl distributions is the same, and only a slightly larger amplitude of them is obtained
in the case of the hybrid functional (HSE06). With both choices of the exchange-correlation functional, 
the number of Cl in the first coordination shell of Cu is close to 2. In the Cl-Cl 
partial distributions, there is a tiny shift towards smaller distances with the HSE06 
with respect to the PBE distribution.

\begin{figure}[h]
	\centerline{\includegraphics[scale=0.6]{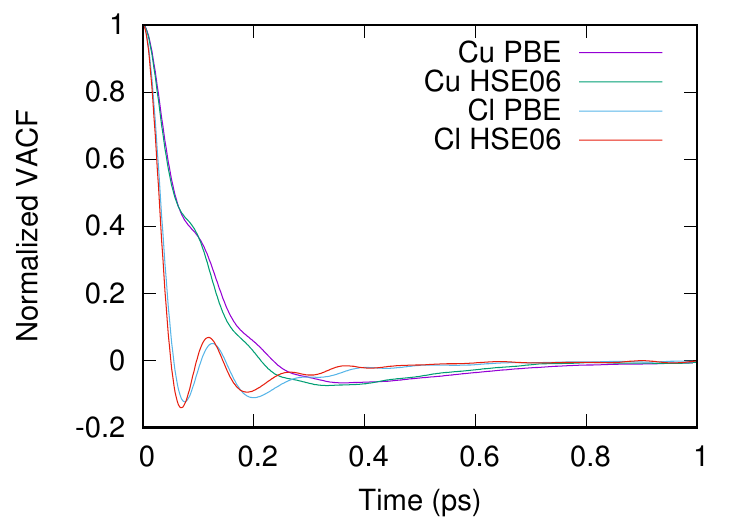}}
\caption{(Colour online) Velocity autocorrelation functions of Cu and Cl in molten CuCl from 
        \textit{ab initio} simulations with PBE and HSE06.} \label{vacf}
\end{figure}

The velocity autocorrelation functions (VACF) \cite{Boo}
$$
\psi_l(t)=\langle {\bf v}_{l,j}(t){\bf v}_{l,j}(t=0)\rangle_{j,0}, \quad l=A,B,
$$
are single-particle time correlation functions, yet
they provide valuable information about cage effects, and their Fourier spectra indicate the 
frequency domains of the contributions from the different species to the spectra
of collective excitations. The statistical average of VACF is performed over all particles of the kind $l$ and different time origins of VACF.  In figure~\ref{vacf} we show the velocity autocorrelation functions of the Cu
and Cl ions. For both types of ions, one observes a well defined cage effect, where, due to interaction
with nearest neighbors, the particle  moves in opposite direction in comparison with
its direction at $t=0$, leading to the negative values of the velocity autocorrelation
function. Typical for lighter particles, the Cl ions show much faster oscillations,
at shorter times, while the heavier Cu particles have the negative region of VACFs at almost 
$t\sim 0.3$--0.4~ps. The difference due to the different exchange-correlation functional is 
small and qualitatively the single-particle dynamics of the Cu and Cl ions is similar in 
both of the AIMD simulations.

\begin{figure}
	\centerline{\includegraphics[width=0.45\textwidth]{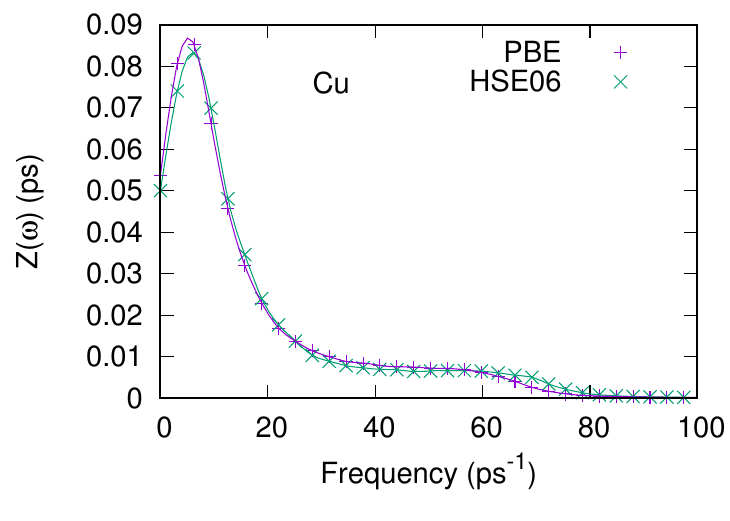}
	            \includegraphics[width=0.45\textwidth]{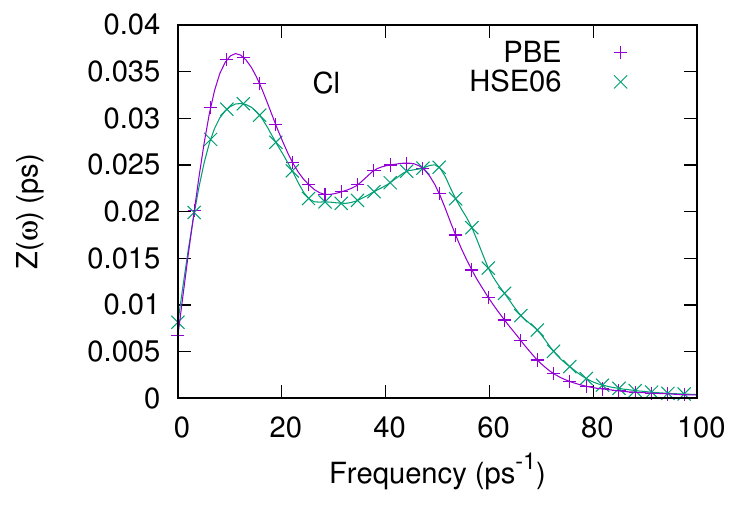}}
\caption{(Colour online) Fourier spectrum of velocity autocorrelation functions of Cu and Cl 
         in molten CuCl from \textit{ab initio} simulations with PBE and HSE06.} \label{FTvacf} 
\end{figure}

The Fourier spectra of the velocity autocorrelation functions, shown in figure~\ref{FTvacf},  
evidence that there should be typical frequencies $\sim 10$~ps$^{-1}$ in the 
collective dynamics of Cu and Cl ions, while frequencies $\sim 50$~ps$^{-1}$
should be typical for short-wavelength oscillations of Cl ions. Note, that 
the Fourier spectra of VACFs show ionic contributions to vibrational density 
of states of the melt. The effect of different exchange-correlation is mainly 
in a small shift of vibrational density of states towards higher frequencies 
in the case of HSE06. 

\begin{figure}
	\centerline{\includegraphics[scale=0.6]{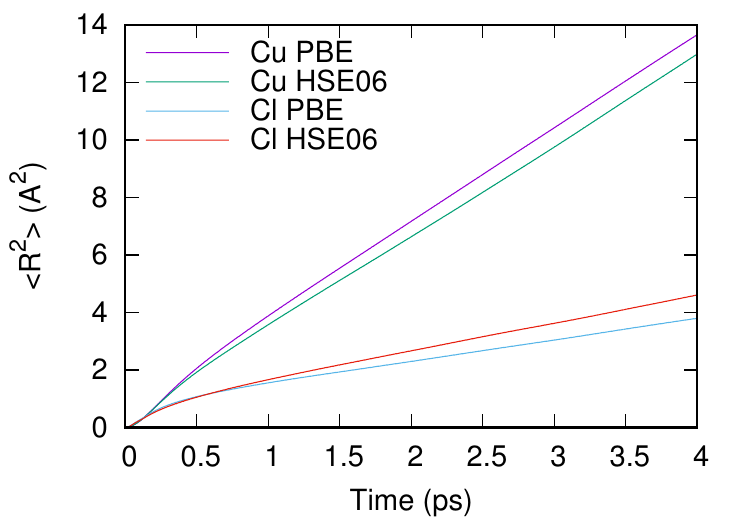}}
\caption{(Colour online) Mean square displacements of Cu and Cl in molten CuCl from 
        \textit{ab initio} simulations with PBE and HSE06.} \label{msd}
\end{figure}

Mean square displacements (MSD) of particles
$$
\langle R^2 \rangle_l(t)=\langle |{\bf r}_{l,j}(t)-{\bf r}_{l,j}(t=0)|^2\rangle_{j,0}, \quad l=A,B,
$$
provide an information about diffusive motion of particles in the melt. 
As in the case of VACFs, the indices of statistical average mean the average 
over all $j$-particles of kind $l$ and different time origins of the time 
correlation function.
It is immediately 
seen from figure~\ref{msd} with MDSs of Cu and Cl ions that the diffusivity of heavier Cu ions is essentially 
higher, which is typical of ionic superconductors like AgCl~\cite{Wan17}. The effect of the 
exchange-correlation on diffusion is quite small for Cu ions: the time of crossover from 
ballistic to diffusive regime is different, while the slope of linear with time long-time behavior 
remains very similar in PBE and HSE06 with $D_\text{Cu}=0.540$ and $0.537$~\AA$^2$/ps, 
respectively. In the case of Cl ions, the PBE provides a smaller diffusion coefficient than 
the HSE06: $D_\text{Cl}=0.124$ and $0.162$~\AA$^2$/ps, respectively. Different diffusion constants of species define their contributions to the ionic part of conductivity. The ionic conductivity proper can be easily calculated from a Green-Kubo expression in classical MD simulations with fixed 
charges of ions, although in AIMD it is extremely difficult to estimate the charge currents 
needed for such Green-Kuboo integration. For the semimetallic systems, we would also expect  a 
non-zero electronic 
contribution to the conductivity, although here we did not manage to calculate
the electronic conductivity from our AIMD simulations. It will be reported 
elsewhere.

\begin{figure}
	\centerline{\includegraphics[width=0.45\textwidth]{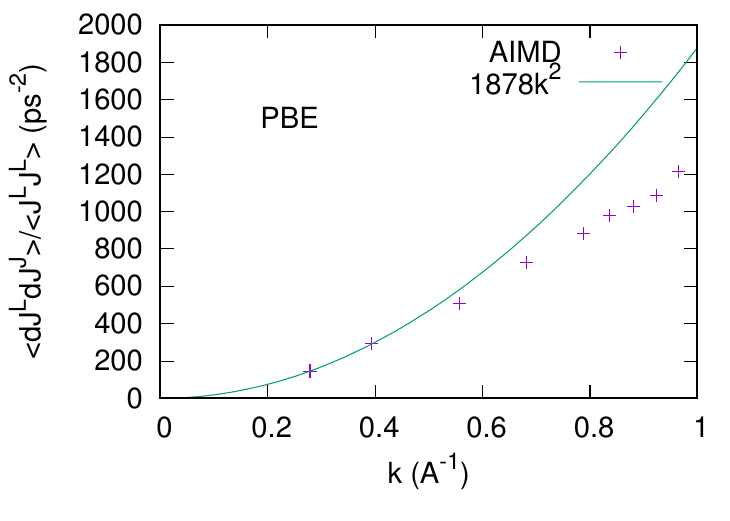}
	            \includegraphics[width=0.45\textwidth]{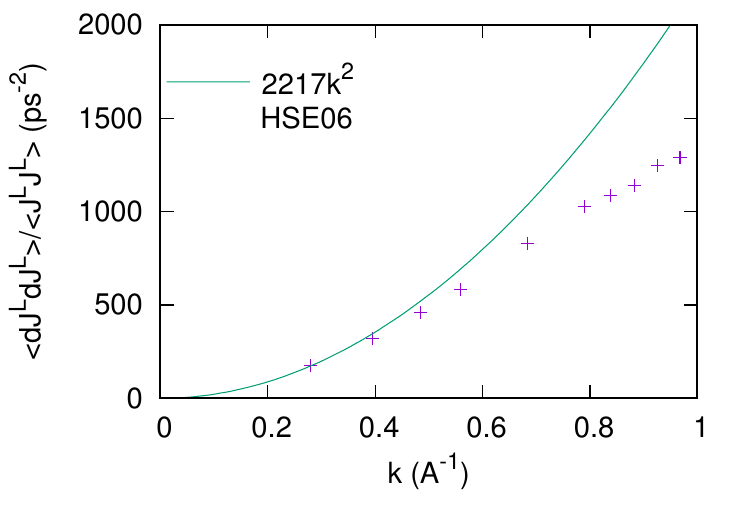}}
\caption{(Colour online) Normalized second frequency moment of the total current spectral function, obtained from \textit{ab initio} simulations with PBE and HSE06.} \label{djdj}
\end{figure}

The normalized second frequency moment of the total current spectral function is defined as 
\begin{equation}\label{w2J}
\langle \omega^2_\mathrm{tot}\rangle (k)=\frac{\langle {\dot J}^L_\mathrm{tot}(-k,0) {\dot J}^L_\mathrm{tot}(k,t)\rangle}
{\langle J^L_\mathrm{tot}(-k,0) J^L_\mathrm{tot}(k,t)\rangle}
\end{equation}
where the longitudinal component of total mass-current is defined as 
\begin{equation}\label{Jtot}
J^L_\mathrm{tot}(k,t)=\sqrt{c_A}J^L_A(k,t)+\sqrt{c_B}J^L_B(k,t)
\end{equation}
with $c_A$ and $c_B=1-c_A$ being the concentrations of ions of the kinds $A$ and $B$ in the system.
It is important that the long-wavelength limit of $\langle \omega^2_\mathrm{tot}\rangle$ should be directly related to the high-frequency speed of sound $c_{\infty}$:
\begin{equation}\label{cinf}
\langle \omega^2_\mathrm{tot}\rangle(k\to 0)= c^2_{\infty}k^2~.
\end{equation}
In figure~\ref{djdj} we show how the normalized second frequency moment of 
the total current spectral functions, directly calculated in AIMD with PBE and HSE06
exchange-correlation, corresponds to its correct long-wavelength asymptote. 
This allows one to estimate from (\ref{cinf}) the value of the high-frequency 
speed of sound $c_{\inf}=4333.5$~m/s for PBE and $4708.5$~m/s for HSE06. 

\begin{figure}[h]
	\centerline{\includegraphics[scale=0.60]{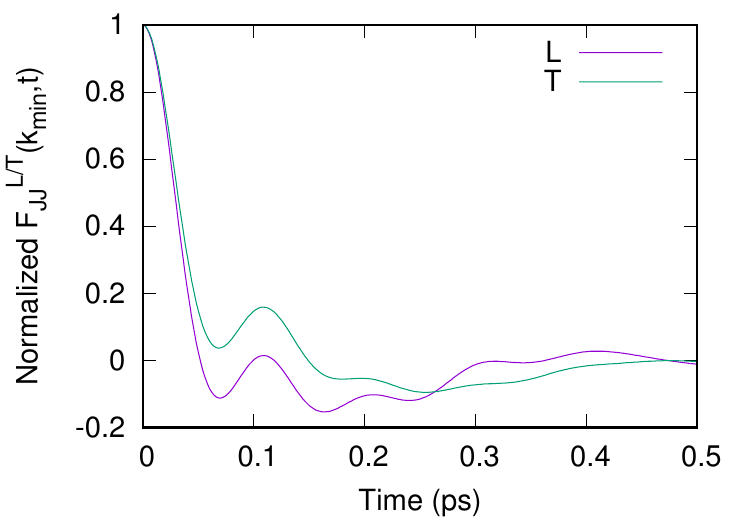}}
\caption{(Colour online) Normalized longitudinal and transverse concentration-current 
         autocorrelation functions at the smallest wave number $k_\mathrm{min}=
         0.2786$~\AA$^{-1}$, obtained in AIMD with PBE.
         } \label{Fxx}
\end{figure}

In typical molten salts such as NaCl or NaI, one observed a gap between the
long-wavelength longitudinal (LO) and transverse (TO) optic modes, similarly as this is 
in ionic crystals according to the Lyddane-Sachs-Teller theory \cite{Lyd41}. In binary 
liquids, the damped optic modes contribute to the shape of concentration current 
autocorrelation functions ${\langle J^{L/T}_{c}(-k,t=0) J^{L/T}_{c}(k,t)\rangle}$, 
where the concentration current is defined as follows:
\begin{equation}\label{JLTc}
J^{L/T}_{c}(k,t)=\sqrt{c_B}J^{L/T}_A(k,t)-\sqrt{c_A}J^{L/T}_B(k,t)~.
\end{equation}
The concentration current autocorrelation functions in the long-wavelength region 
indicate different frequency of damped oscillations for  L and T dynamics in molten salts. However,
in case of our simulations of molten CuCl, we observed (see figure~\ref{Fxx}) practically 
identical frequencies
of LO and TO modes contributing to the $J^{L/T}_{c}(k_\mathrm{min},t)$ functions at the 
smallest wave vectors accesible in the simulations. This is consistent with the practically
zero gap between localized and delocalized electronic states, which means a semi-metallic
state of CuCl in AIMD simulations with PBE. Obviously in this case the 
LO-TO gap in the long-wavelength region should vanish.

\begin{figure}
	\centerline{\includegraphics[width=0.45\textwidth]{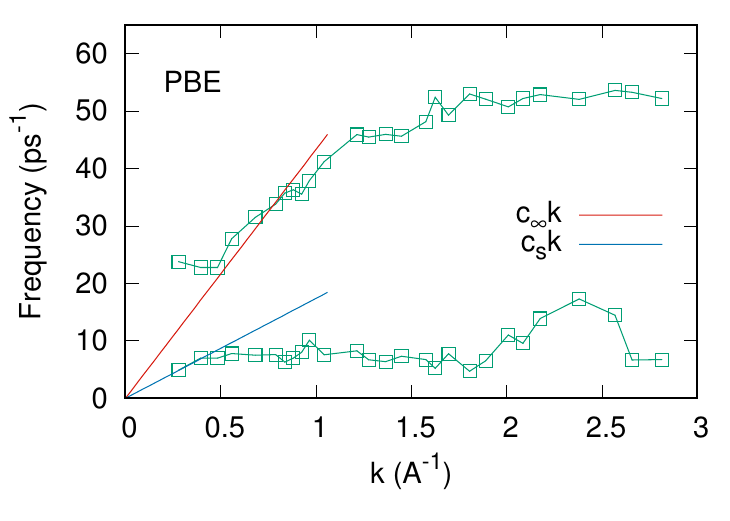}
	            \includegraphics[width=0.45\textwidth]{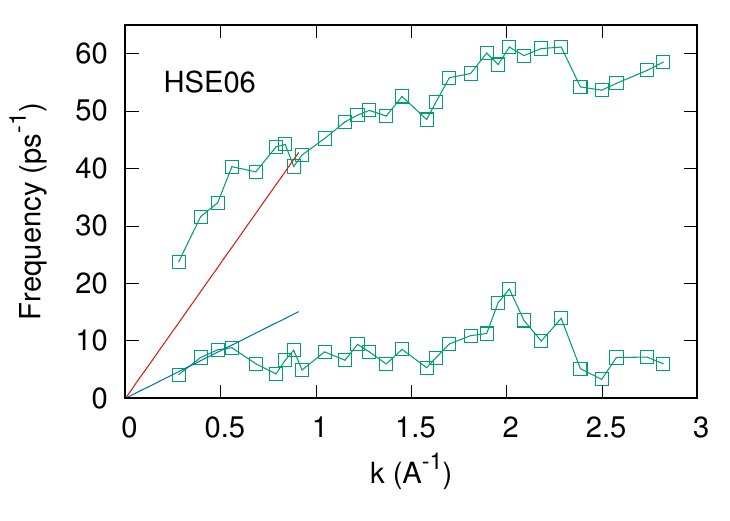}}
\caption{(Colour online) Dispersion (imaginary parts) of two propagating eigenmodes in molten CuCl 
         from the GCM analysis 
         of time correlation functions, obtained from \textit{ab initio} simulations \cite{Bry13,Bry23}
         with PBE and HSE06. Straight lines in long-wavelength region correspond
         to the high-frequency sound with $c_{\infty}=4333.5$~m/s (PBE) and $4708.5$~m/s (HSE06),
         and the hydrodynamic sound \cite{Bry23b} with $c_s=1760$~m/s (PBE) 
         and $1660$~m/s (HSE06).} \label{wk} 
\end{figure}

The dispersion of longitudinal collective excitations from AIMD simulations with 
PBE and HSE06 were obtained by the GCM methodology \cite{deS88,Mry95,Bry05,Bry23} 
from AIMD-derived 
time correlation functions, which were used to obtain matrix elements of the 
$8\times 8$ generalized hydrodynamic matrix ${\bf T}(k)$ and corresponding eigenvalues. Among the eigenvalues, the pairs of complex-conjugated 
ones correspond to the propagating modes. The dispersion of two branches of 
longitudinal propagating eigenmodes is shown in figure~\ref{wk}. In the long-wavelength region, 
at $k<0.5$~\AA$^{-1}$, one may clearly distinguish the longitudinal acoustic (LA) and optic (LO) modes.
The LA branch  in the long-wavelength limit tends to hydrodynamic dispersion law
$\omega_\text{LA}(k\to 0)=c_sk$, while the LO mode tends to a non-zero frequency 
$\sim 26$~\AA$^{-1}$. The macroscopic dispersion of high-frequency (elastic) sound 
$c_{\infty}k$ shows how the LA branch should rise towards higher frequencies outside 
the hydrodynamic regime. Instead, the LO branch tends to lower frequencies and 
recovers the characteristic frequency $\sim 10$~\AA$^{-1}$ seen in vibrational
density of states from Fourier spectra of VACFs for Cl and Cu. The high-frequency 
branch with increasing wave numbers tends to another characteristic frequency 
$\sim 50$~\AA$^{-1}$ for PBE and $\sim 60$~\AA$^{-1}$ for HSE06, in agreement with the
Fourier spectra of VACFs. The high-frequency branches in figure~\ref{wk} at large wave numbers 
correspond to local oscillations of Cl particles. There is an increase in frequencies 
in the range of wave numbers 1.9--2.3\AA$^{-1}$, which was ascribed to the interaction of the 
low-frequency modes with low-frequency heat waves, which appeared in this region of wave numbers
as additional pair of complex-conjugated eigenvalues of the generalized hydrodynamic matrix.
Note, that more noisy dispersion in the case of HSE06 simulations was connected with much 
lower number of configurations from AIMD production run.

\section{Conclusion}

We performed \textit{ab initio} simulations of molten CuCl with two exchange-correlation functionals,
PBE and HSE06, and analysis of its single-particle and collective dynamics. The main conclusions
of this study are as follows:

\begin{enumerate}[label=\roman*)]
	\item We did not observe some essential changes in partial pair distribution functions from AIMD with different exchange-correlation functionals. The main discrepancy with experimental neutron diffraction experiments is in too high amplitude and location of the first maximum of the Cu-Cu distribution  function;
	\item The electron density of states in molten CuCl does not show a gap between occupied and unoccupied states in simulations with PBE, while a small gap appears in AIMD with HSE06;
	\item Analysis of mean square displacements makes evidence, that the diffusion constant of  heavier Cu ions is 3-4 times higher than the diffusivity of Cl ions, which is typical of  superionic conductors;
	\item We obtained the dispersion of two branches of longitudinal collective excitations for molten CuCl: the acoustic branch  in the long-wavelength limit tends to hydrodynamic dispersion law with hydrodynamic speed of sound 1760~m/s in simulations with PBE and 1660~m/s with HSE06. The estimated values of the high-frequency (elastic) speed of sound, 4333.5~m/s for PBE and 4708.5~m/s for HSE06 are in agreement with previous simulations of molten CuCl \cite{Bry23} and point out the formation of the ``fast sound'' outside the hydrodynamic region.
\end{enumerate}

\section*{Acknowledgements}
TB was supported by National Research Foundation of Ukraine grant agreement 2023.05/0019. 
This project was provided with computing HPC and storage resources by GENCI at CINES 
thanks to the grant 2026-A0200913452 on the supercomputer partition GENOA/AdAstra.



\ukrainianpart

\title{Першопринципне дослідження колективної динаміки в розплаві CuCl}

\author{Т. Брик\refaddr{label1,label2}, А. П. Сейтсонен\refaddr{label3}}
\addresses{
	\addr{label1} Iнститут фiзики конденсованих систем iменi I. Р. Юхновського НАН України, вул. Свєнціцького, 1, 79011 Львів, Україна
	\addr{label2} Національний університет ``Львівська Політехніка'', вул. С. Бандери, 12,  79013 Львів, Україна
	\addr{label3} Хімічний факультет, Вища нормальна школа, 24 вул. Льомон, 75005 Париж, Франція
}

\makeukrtitle

\begin{abstract}
	\tolerance=3000%
	Ми повідомляємо про моделювання методом \textit{ab initio} молекулярної динаміки та аналіз колективної динаміки розплаву CuCl при температурі 773~K. Статичні та 
	динамічні властивості порівнюються з моделювання з різним врахуванням обмінно-кореляційних ефектів: в рамках узагальненого градієнтного наближення
	PBE та за допомогою гібридного функціоналу з екранованим точним обміном HSE06. Густина електронних станів свідчить про практично відсутню щілину для  PBE, тоді як гібридний 
	функціонал приводить до малої щілини $\sim 0.2$~eV. Дисперсія акустичної та оптичнох віток колективних збуджень була отримана в рамках обох наближень для обмінно-кореляційних ефектів з аналізу 
	часових кореляційних функцій використовуючи підхід узагальнених колективних мод.
	\keywords розплави солей, закон дисперсії, поширення звуку, оптичні збудження, ab initio молекулярна динаміка
	
\end{abstract}


\begin{thebibliography}{10}
	\bibitem{Mar}
	March~N.~H., Tosi~M.~P., Coulomb Liquids, Academic Press,
	London, 1984.
	\bibitem{Han}
	Hansen~J.-P., McDonald~I.~R., Theory of simple liquids: with applications to
	soft matter, Academic Press, Elsevier, Oxford, Amstersdam, fourth edn., 2013,
	\doi{10.1016/C2010-0-66723-X}.
	\bibitem{Gia76}
	Giaquinta~P.~V., Parrinello~M., Tosi~M.~P.,
	Phys. Chem. Liq., 1976, \textbf{5}, 305, \doi{10.1080/00319107608084126}.
	\bibitem{Par79}
	Parrinello~M., Tosi~M.~P., Riv. Nuovo Cimento, 1979,
	\textbf{2}, 1, \doi{10.1007/BF02724355}.
	\bibitem{Rov86}
	Rovere~M., Tosi~M.~P., Rep. Prog. Phys., 1986,
	\textbf{49}, 1001, \doi{10.1088/0034-4885/49/9/002}.
	\bibitem{Bry04}
	Bryk~T., Mryglod~I., J. Phys.: Condens. Matter, 2004,
	\textbf{16}, L463,
	\doi{10.1088/0953-8984/16/41/L06}.
	\bibitem{Edw75}
	Edwards~F.~G., Enderby~J.~E., Howe~R.~A., Page~D.~I.,
	J. Phys. C: Solid State Phys., 1975, \textbf{8}, 3483, \doi{10.1088/0022-3719/8/21/018}.
	\bibitem{Dem04}
	Demmel~F., Hosokawa~S., Lorenzen~M., Pilgrim~W.-C.,
	Phys. Rev. B, 2004, \textbf{69}, 012203, \doi{10.1103/PhysRevB.69.012203}.
	\bibitem{Dem05}
	Demmel~F., Hosokawa~S., Pilgrim~W.-C., Tsutsui~S.,
		Nucl. Instrum. Methods Phys. Res., Sect. B, 2005,
	\textbf{238}, 98, \doi{10.1016/j.nimb.2005.06.025}.
	\bibitem{Hos19}
	Hosokawa~S., Inui~M., Bryk~T., Mryglod~I.,
	Pilgrim~W.-C., Kajihara~Y., Matsuda~K., Ohmasa~Y.,
	Tsutsui~S., Condens. Matter Phys., 2019,
	\textbf{22}, 43602,
	\doi{10.5488/CMP.22.43602}.
	\bibitem{Dem21}
	Demmel~F., Hosokawa~S., Pilgrim~W.-C.,
	J. Phys.: Condens. Matter, 2021, \textbf{33}, 375103, \doi{10.1088/1361-648X/ac101c}.
	\bibitem{Dix75}
	Dixon~M., Sangster~M.~J.~L.,
	J. Phys. C: Solid State Phys., 1975, \textbf{8}, L8, \doi{10.1088/0022-3719/8/1/002}.
	\bibitem{Cic76}
	Ciccotti~G., Jacucci~G., McDonald~I.~R.,
	Phys. Rev. A, 1976, \textbf{13}, 426, \doi{10.1103/PhysRevA.13.426}.
	\bibitem{San76}
	Sangster~M.~J.~L., Dixon~M.,
	Adv. Phys., 1976, \textbf{25}, 247, \doi{10.1080/00018737600101392}.
	\bibitem{Dix76}
	Dixon~M., Sangster~M.~J.~L.,
	J. Phys. C: Solid State Phys., 1976, \textbf{9}, L5, \doi{10.1088/0022-3719/9/1/002}.
	\bibitem{Dix77}
	Dixon~M., Sangster~M.~J.~L.,
	J. Phys. C: Solid State Phys., 1977, \textbf{10}, 3015, \doi{10.1088/0022-3719/10/16/011}.
	\bibitem{Ada77}
	Adams~E.~M., McDonald~I.~R., Singer~K.,
	Proc. R. Soc. A, 1977, \textbf{357}, 37, \doi{10.1098/rspa.1977.0154}.
	\bibitem{Anw03}
	Anwar~J., Frenkel~D., Noro~M. G.,
	J. Chem. Phys., 2003, \textbf{118}, 728, \doi{10.1063/1.1522375}.
	\bibitem{Bry05}
	Bryk~T., Mryglod~I.,
	Phys. Rev. B, 2005, \textbf{71}, 132202, \doi{10.1103/PhysRevB.71.132202}.
	\bibitem{Coc25}
	Cockrel~C., Dragovic~A.,
	Phys. Fluids, 2025, \textbf{37}, 103104, \doi{10.1063/5.0286261}.
	\bibitem{Sti68}
	Stillinger~F.~H., Lovett~R.,
	J. Chem. Phys., 1968, \textbf{49}, 1991, \doi{10.1063/1.1670358}.
	\bibitem{Bry08}
	Bryk~T., Mryglod~I.,
	Chem. Phys. Lett., 2008, \textbf{466}, 56, \doi{10.1016/j.cplett.2008.10.045}.
	\bibitem{Bry00}
	Bryk~T., Mryglod~I.,
	J. Phys.: Condens. Matter, 2000, \textbf{12}, 6063, \doi{10.1088/0953-8984/12/28/305}.
	\bibitem{Bry02}
	Bryk~T., Mryglod~I.,
	J. Phys.: Condens. Matter, 2002, \textbf{14}, L445, \doi{10.1088/0953-8984/14/25/102}.
	\bibitem{Lyd41}
	Lyddane~R., Sachs~R., Teller~E.,
	Phys. Rev., 1941, \textbf{59}, 673, \doi{10.1103/PhysRev.59.673}.
	\bibitem{Mar82}
	March~N.~H., Parrinello~M.,
	Collective Effects in Solids and Liquids,
	Hilger, Bristol, 1982.
	\bibitem{Bry11b}
	Bryk~T., Wax~J.-F.,
	J. Chem. Phys., 2011, \textbf{135}, 154510, \doi{10.1063/1.3651170}.
	\bibitem{Chu96}
	Chushak~Ya., Bryk~T., Baumketner~A., Kahl~G.,
	Hafner~J., Phys. Chem. Liq., 1996, \textbf{32}, 87, \doi{10.1080/00319109608030709}.
	\bibitem{Wes92}
	Westerhuijs~P., Montfrooij~W., de~Graaf~L.~A.,
	de~Schepper~I.~M., Phys. Rev. A, 1992,
	\textbf{45}, 3749, \doi{10.1103/PhysRevA.45.3749}.
	\bibitem{Bry97}
	Bryk~T., Mryglod~I., Kahl~G.,
	Phys. Rev. E, 1997, \textbf{56}, 2903, \doi{10.1103/PhysRevE.56.2903}.
	\bibitem{Kle14}
	Klevets~I., Bryk~T.,
	J. Chem. Phys., 2014, \textbf{141}, 214504, \doi{10.1063/1.4902543}.
	\bibitem{Bry20}
	Bryk~T., Pierleoni~C., Ruocco~G., Seitsonen~A.~P.,
	J. Mol. Liq., 2020, \textbf{312}, 113274, \doi{10.1016/j.molliq.2020.113274}.
	\bibitem{Bry09}
	Bryk~T., Mryglod~I.,
	Phys. Rev. B, 2009, \textbf{79}, 184206, \doi{10.1103/PhysRevB.79.184206}.
	\bibitem{Bry10b}
	Bryk~T., Mryglod~I.,
	Int. J. Quantum Chem., 2010, \textbf{110}, 38, \doi{10.1002/qua.22327}.
	\bibitem{Bry23}
	Bryk~T., Kopcha~M., Ruocco~G.,
	J. Mol. Liq., 2023, \textbf{387}, 122622, \doi{10.1016/j.molliq.2023.122622}.
	\bibitem{Bry24}
	Bryk~T., Seitsonen~A.~P., Ruocco~G.,
	J. Chem. Phys., 2024, \textbf{161}, 194503,
	\doi{10.1063/5.0239921}.
	\bibitem{Kle79}
	Kleinman~L., Mednick~K.,
	Phys. Rev. B, 1979, \textbf{20}, 2487, \doi{10.1103/PhysRevB.20.2487}.
	\bibitem{Car63}
	Cardona~M.,
	Phys. Rev., 1963, \textbf{129}, 69, \doi{10.1103/PhysRev.129.69}.
	\bibitem{Pag71}
	Page~D.~I., Mika~I.,
	J. Phys. C: Solid State Phys., 1971, \textbf{4}, 3034, \doi{10.1088/0022-3719/4/18/009}.
	\bibitem{Eis82}
	Eisenberg~S., Jal~J.-F., Dupuy~J., Chieux~P.,
	Knoll~W., Philos. Mag. A, 1982, \textbf{46}, 195, \doi{10.1080/01418618208239914}.
	\bibitem{Alc16}
	Alcaraz~O., Trull\` as~J., Tahara~S., Kawakita~Y.,
	J. Chem. Phys., 2016, \textbf{145}, 094503, \doi{10.1063/1.4962181}.
	\bibitem{Hoh64}
	Hohenberg~P., Kohn~W.,
	Phys. Rev., 1964, \textbf{136}, B864,
	\doi{10.1103/PhysRev.136.B864}.
	\bibitem{Lip99}
	Lippert~G., Hutter~J., Parrinello~M.,
	Theor. Chem. Acc., 1999, \textbf{103}, 124--140, \doi{10.1007/s002140050523}.
	\bibitem{CP2K}
	Iannuzzi~M., Wilhelm~J., Stein~F., Bussy~A.,
	Elgabarty~H., Golze~D., Hehn~A.-S., Graml~M.,
	Marek~S., G\"okmen~B.~S. et al.,
	J. Phys. Chem. B, 2026, \textbf{130}, 1237--1310,
	\doi{10.1021/acs.jpcb.5c05851}.
	\bibitem{Bry10}
	Bryk~T., Mryglod~I., Scopigno~T., Ruocco~G.,
	Gorelli~F., Santoro~M.,
	J. Chem. Phys., 2010, \textbf{133}, 024502, \doi{10.1063/1.3442412}.
	\bibitem{Goe96}
	Goedecker~S., Teter~M., Hutter~J.,
	Phys. Rev. B, 1996, \textbf{54}, 1703,
	\doi{10.1103/PhysRevB.54.1703}.
	\bibitem{Per96}
	Perdew~J.~P., Burke~K., Ernzerhof~M.,
	Phys. Rev. Lett., 1996, \textbf{77}, 3865,
	\doi{10.1103/PhysRevLett.77.3865}.
	\bibitem{Kru06}
	Krukau~A.~V., Vydrov~O.~A., Izmaylov~A.~F.,
	Scuseria~G.~E.,
	J. Chem. Phys., 2006, \textbf{125}, 224106,
	\doi{10.1063/1.2404663}.
	\bibitem{Hey03}
	Heyd~J., Scuseria~G.~E., Ernzerhof~M.,
	J. Chem. Phys., 2003, \textbf{118}, 8207,
	\doi{10.1063/1.1564060}.
	\bibitem{Boo}
	Boon~J.-P., Yip~S.,
	Molecular Hydrodynamics, McGraw-Hill,
	New York, 1980.
	\bibitem{Wan17}
	Wang~J., Zhang~G., Liu~H., Wang~Q., Shen~W., Yan~Y., Liu~C., Han~Y., Gao~C.,
	Appl. Phys. Lett., 2017, \textbf{111}, No.~3, 031907,
	\doi{10.1063/1.4995247}.
	\bibitem{deS88}
	de~Schepper~I.~M., Cohen~E.~G.~D., Bruin~C.,
	van~Rijs~J.~C., Montfrooij~W., de~Graaf~L.~A.,
	Phys. Rev. A, 1988, \textbf{38}, 271, \doi{10.1103/PhysRevA.38.271}.
	\bibitem{Mry95}
	Mryglod~I.~M., Omelyan~I.~P., Tokarchuk~M.~V.,
	Mol. Phys., 1995, \textbf{84}, 235, \doi{10.1080/00268979500100181}.
	\bibitem{Bry13}
	Bryk~T., Ruocco~G.,
	Mol. Phys., 2013, \textbf{111}, 3457, \doi{10.1080/00268976.2013.838313}.
	\bibitem{Bry23b}
	Bryk~T., Ruocco~G., Seitsonen~A.~P.,
	Sci. Rep., 2023, \textbf{13}, 18042, \doi{10.1038/s41598-023-45338-2}.
	
\end{thebibliography}
\end{document}